\documentclass[11pt]{article}
\usepackage[paperwidth=8.8in,paperheight=11.6in,left=.72in,right=.72in,top=.78in,bottom=.8in]{geometry}
\usepackage{amsmath,amssymb,booktabs,graphicx,caption,xcolor}
\usepackage[numbers,sort&compress]{natbib}
\usepackage[hidelinks]{hyperref}
\definecolor{navy}{HTML}{193443}\definecolor{sea}{HTML}{007773}
\newcommand{\plate}[2]{\par\begingroup\medskip\noindent\includegraphics[width=\linewidth]{assets/en/#1.pdf}\par\vspace{-3pt}\captionof{figure}{#2}\label{fig:#1}\medskip\endgroup}
\newcommand{\page}[2]{\clearpage{\color{sea}\small\sffamily\bfseries #1}\par{\color{navy}\LARGE\sffamily\bfseries #2}\par\smallskip}
\newcommand{\tagline}[1]{{\color{sea}\sffamily\bfseries #1}\quad}
\hypersetup{pdfauthor={Qineng Wang, Huihui Li, Kanglin Yin, Hairun Xie}}
\begin{document}

{\sffamily\color{navy}\fontsize{24.88}{29}\selectfont\bfseries General-Purpose Agents for Specialized Solvers\par}
{\sffamily\Large How the physical scope of a problem changes the cost of solving it\par}\bigskip
{\linespread{1.05}\selectfont\textbf{\mbox{Qineng Wang}, \mbox{Huihui Li}, \mbox{Kanglin Yin}, \mbox{Hairun Xie\textsuperscript{*}}}\par\smallskip\small Key Laboratory for Satellite Digitalization Technology, Innovation Academy for Microsatellites, Chinese Academy of Sciences, Shanghai, China\par\textsuperscript{*}Corresponding author: xiehr@microsate.com\par}
\textbf{Abstract.} A field predictor can be trained for a limited family of operating conditions and a small observation window. How much of the computation can a numerical solver remove under the same restrictions? We distinguish the conditions a program must cover, the fields it must deliver and the state it evolves internally. A coding agent developed numerical procedures for six problems. Three provide contrasts that expose different ways to specialize. For centered shallow-water disturbances, symmetry and restricted updates reduce median latency by a factor of 4.47 within a vectorized implementation. For heat conduction, direct projection onto a plane gives a further factor of 19.12 over extracting the same plane from an optimized volume calculation. For airfoil flow, local computation saves 11.38\% of elapsed time in a paired comparison, yet reuse of meshes reverses the ordering in a separate control. We show how changing the required wake accuracy selects different programs for elapsed time and CPU cost. The resulting frontiers quantify opportunities achieved and missed within a finite set. In a crossed follow-up, all eight centered-only developments used reflection, while all five that allowed displacement retained independent states across the grid midlines. In one program, accounting for a small target during evolution reduced updates by 47.62\% and latency by 38.01\% at fixed output. The global optimum and the independent contribution of an agent remain unknown.

\section*{The question behind a speed comparison}
Suppose an engineer wants the velocity just downstream of an airfoil over a specified range of angles. A solver that also resolves the far field might be doing unnecessary work. It might also be computing information without which the wake is wrong. The distinction matters whenever the input family and the requested observable are narrower than the equations a simulator supports.

Fourier neural operators (FNOs) learn maps between fields \citep{li2021fourier}. Airfoil convolutional networks can deliver flow on a prescribed window \citep{thuerey2020airfoil}. The open simulations and predictors in PDEBench \citep{takamoto2022pdebench} permit direct comparisons with executable numerical programs. Concerns about weak baselines \citep{mcgreivy2024weak} motivate strong controls. Work on language-model solver generation \citep{li2026codepde} raises a further question. What can a general-purpose developer do with the physical restrictions that a practitioner is already willing to accept?

\tagline{Three distinct interventions.} Restricting the initial conditions may impose a symmetry. Restricting the output may permit a projection earlier in a calculation. Restricting the computational domain can create an artificial boundary whose data must be supplied. These interventions have different consequences even when all three reduce the number of cells touched. We ask which consequences persist under fixed reference criteria, how they depend on the requested use and whether another feasible implementation can improve on the submitted ones.

\tagline{Reading the evidence.} Figures 1--6 examine physical requirements. Figures 7--8 separate gains at fixed requirements and changes in delivery conditions. Figure 9 compares the solutions found during development with a further evaluator control. The new crossed experiment appears in Sections S1--S7 so the reader can distinguish the original exploratory findings from an intervention on the instructions given to the developer.
\page{01   /   DEFINITION}{Which solver meets the requested physical scope?}
Let $B$ be a reference program and $P_j$ a specified observation, including its mask and centering convention. For a nonzero reference, set $d_j(M,x)=\|P_jM(x)-P_jB(x)\|_2/\|P_jB(x)\|_2$. Each requirement applies over a set of conditions $X_j$. For a fixed cost statistic $C_D$ on inputs $D$, define
\[ F_{\mathcal A}(X,P,\epsilon)=\min_{M\in\mathcal A}\{ C_D(M): d_j(M,x)\leq\epsilon_j\ \text{for all }x\in X_j,\ \text{all }j\}. \]
One program must cover the entire requirement. We include independent physical checks where specified. With fixed timing inputs and cost, removing constraints retains every feasible program. The minimum can stay flat or fall. A smaller output also changes the delivery operation. The same argument requires that the old solution can be restricted at no greater cost and that the remaining error constraints are implied by the old ones. A relative norm on a new mask need not have that property.
\plate{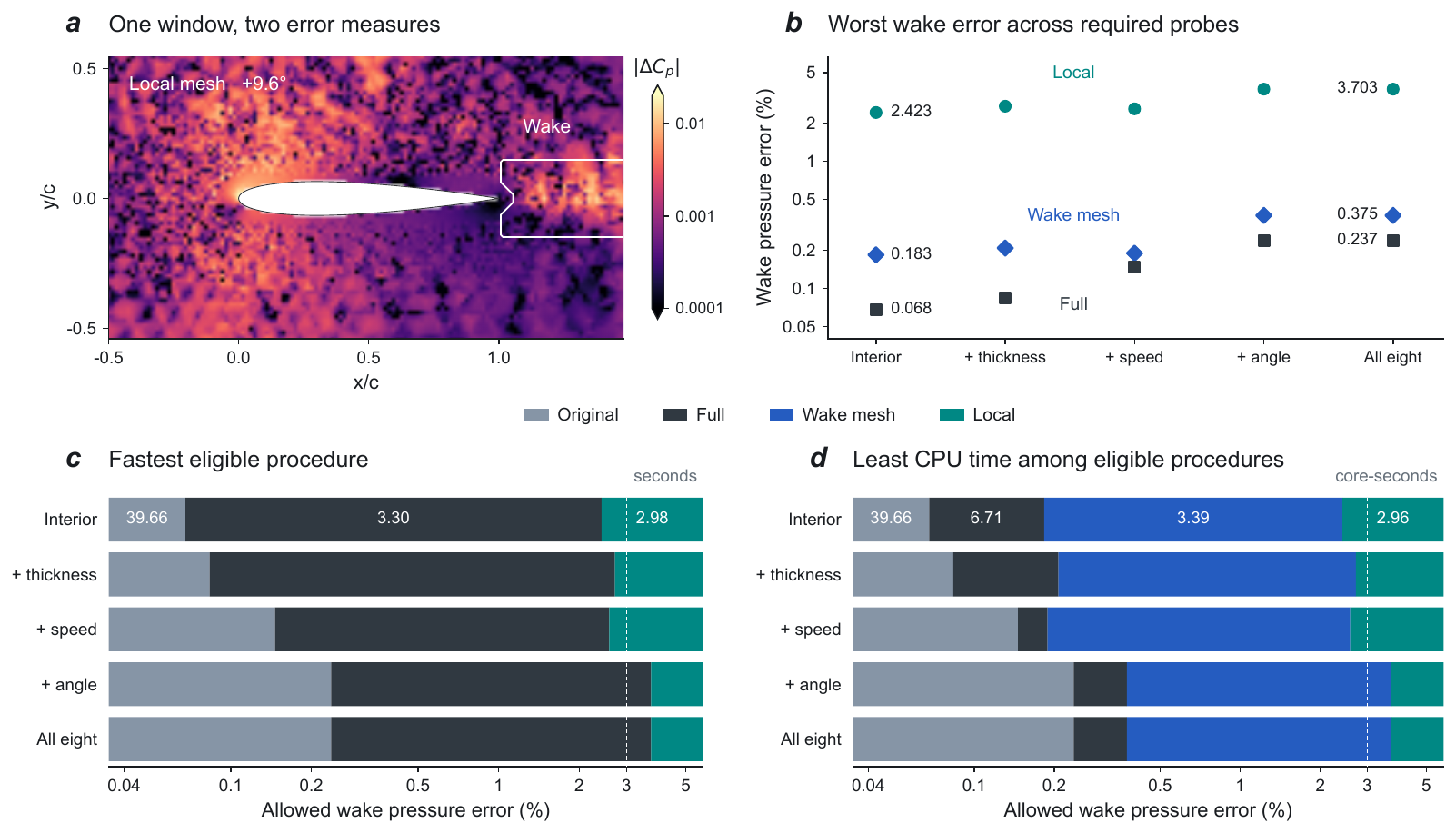}{\textbf{Airfoil requirements select a feasible procedure.} (a) The local pressure coefficient discrepancy at $+9.6^\circ$ and the wake mask. (b) Worst wake discrepancies for each required set. Each addition is to the same two interior probes. (c,d) Color identifies the cheapest feasible program under the indicated cost. The white guide at 3\% is a retrospective reading aid. Timing and whole-window checks use all eight probes throughout.}
\tagline{What changes.} Every probe must meet the original 2\% pressure and 1\% velocity limits. Only the additional wake test varies. Local pressure error reaches 2.423\% on the interior pair and 3.703\% with the outer angles. At 3\%, removing any one of the eight probes still leaves at least one violation. The reference is feasible by construction. Its zero discrepancy conveys no absolute accuracy guarantee.
\page{02   /   OPERATING CONDITIONS}{A symmetric input removes redundant evolution}
The shallow-water problem starts from rest with depth two on a centered disk and one outside it. Every numerical procedure returns 91 full $128^2$ depth fields. The numerical path recovers the disk from the first of ten supplied frames. The FNO uses all ten. A reflected quadrant evolves one representative of each set of four cells, with the corresponding sign changes of momentum. Restricting updates further to an expanding square exploits how far the disturbance has propagated over the finite horizon.
\plate{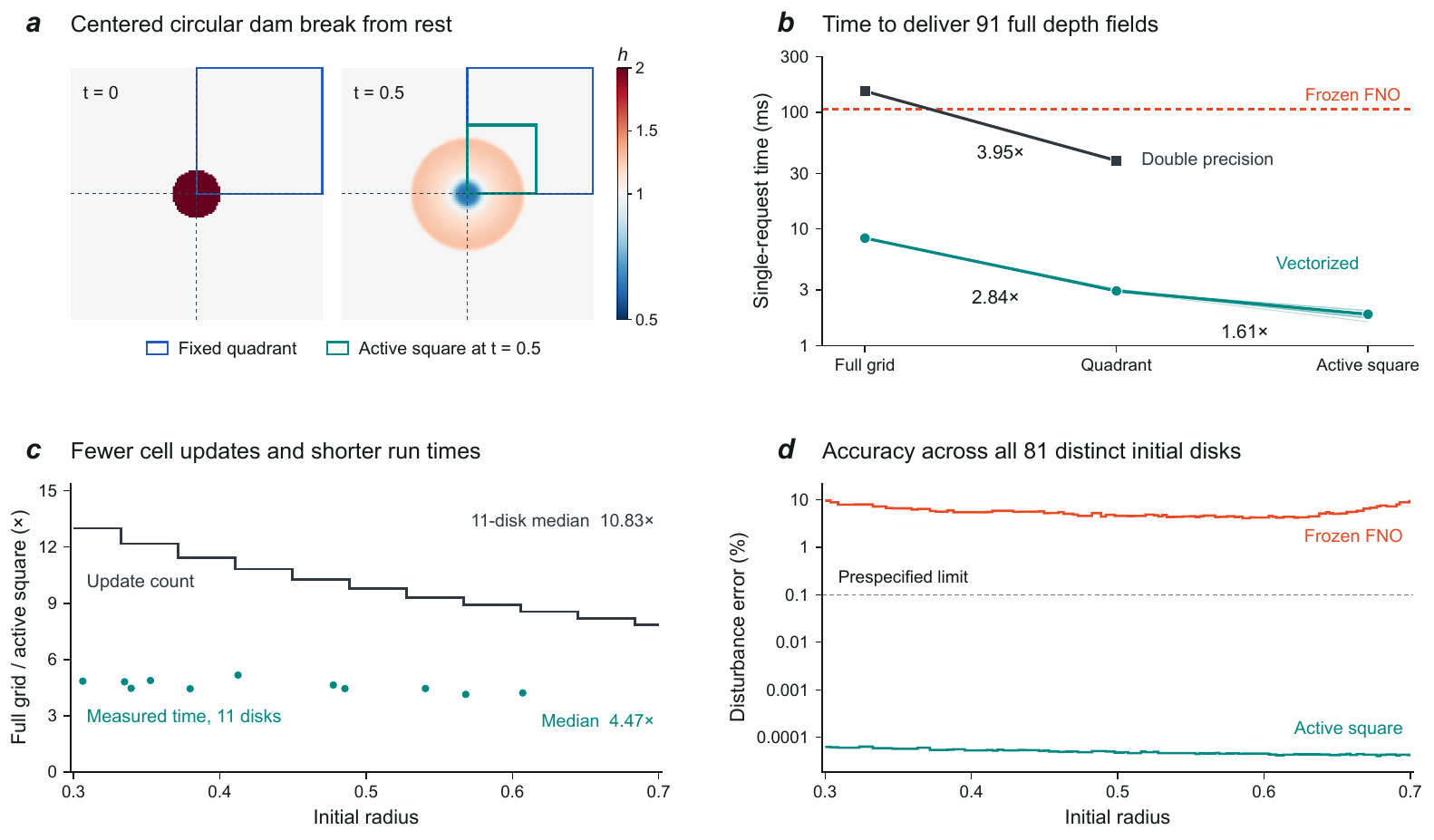}{\textbf{The same full history can require fewer independent updates.} (a) Initial and evolved depth with the quadrant and active square. (b) Eleven distinct inputs, with paired time ratios within each arithmetic implementation. (c) The update count includes vector padding and both directional sweeps. Points are measured time ratios. (d) Comparison with PyClaw over every discrete centered disk in the specified radius range.}
\tagline{Matched computation.} Reflection reduces double-precision latency from 151.91 to 38.55 ms with bitwise agreement at delivery. It moves this implementation across the 106.29 ms FNO timing. The vectorized full grid already takes 8.34 ms. Its fixed quadrant takes 2.94 ms and the expanding region 1.85 ms. Evaluators reconstructed the full-grid vector control from the submitted code. The median paired full-to-active ratio is 4.47, ranging from 4.15 to 5.18. Of 3,276,800 directional updates, 302,432 remain at the median. Reconstruction, memory traffic and per-step overhead do not scale with that count.

\tagline{Scope of verification.} Uniform radii from 0.3 to 0.7 map to 81 discrete initial fields. The eleven matched timings cover 17.07\% of the radius probability. All 81 were available during development. The maximum trajectory or terminal anomaly discrepancy on this family was 0.00006355\%, below 0.1\%. This census establishes neither unseen-family performance nor the cost of allowing a displaced center.
\page{03   /   OUTPUT SUPPORT}{The output can shrink while the input stays large}
On a $64^3$ grid with constant diffusivity and insulated faces, let $H$ be the one-dimensional discrete propagator at time $t$. The target plane is $Y=\sum_z h_z H X_z H^\top$ with $h_z=H[32,z]$. Projecting in depth first eliminates unwanted output planes before the two remaining multiplications. Every timed method retains access to the entire initial volume.
\plate{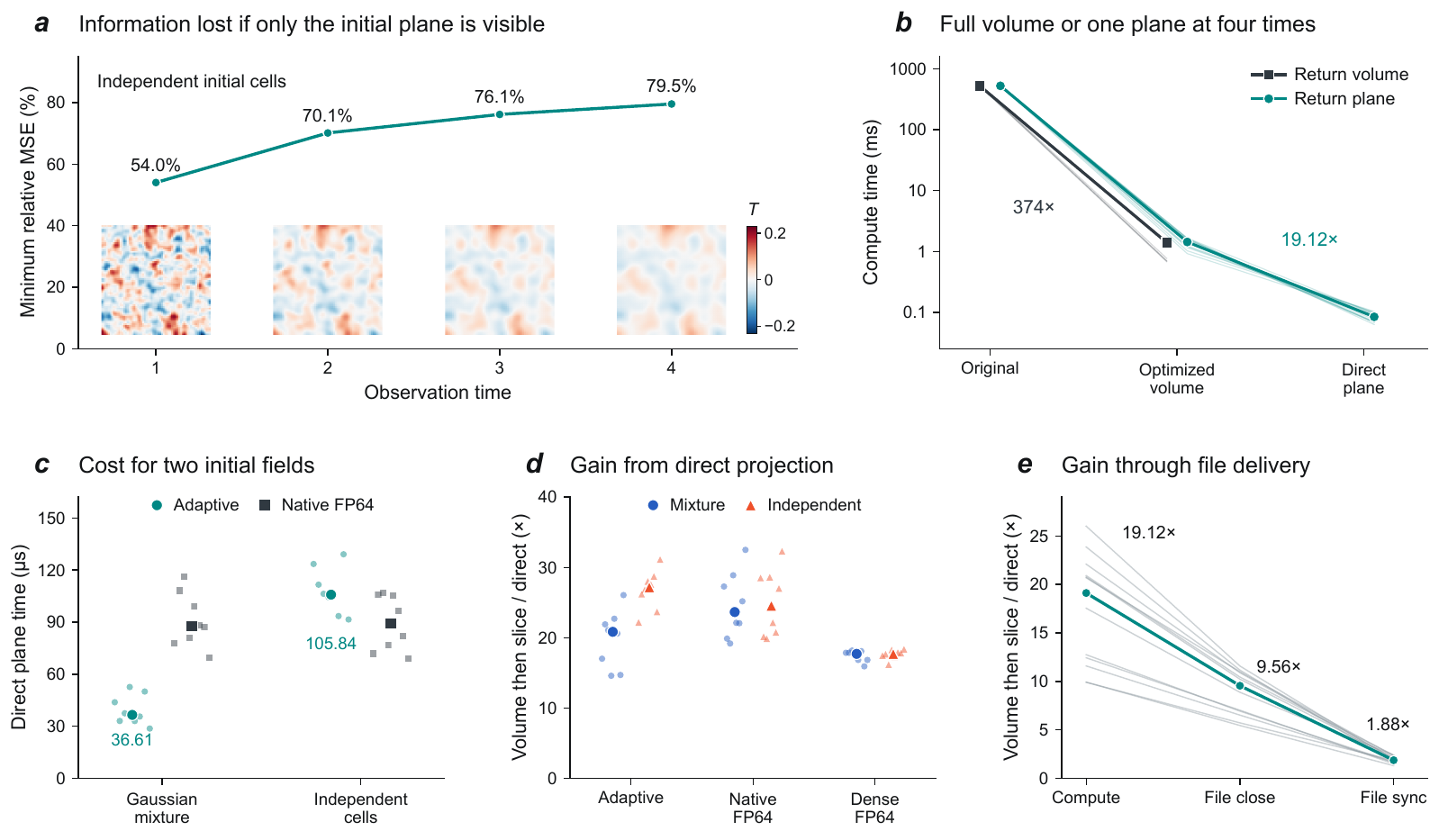}{\textbf{Where the information comes from and where the work goes.} (a) Minimum population error given a single input layer, with reference fields at four times. (b) The volume and plane comparisons have separate endpoints. (c,d) Two additional groups of eight inputs isolate precision selection and projection. (e) Twelve paired inputs measured through computation, file close and synchronization.}
\tagline{A bound on missing information.} For independent identically distributed zero-mean cells of finite positive variance, the conditional mean given $X_{32}$ retains only the term $z=32$. Contributions from different layers are orthogonal in expectation and have the same unweighted energy. The conditional mean minimizes squared loss, so
\[ \inf_g \frac{\mathbb{E}\|Y-g(X_{32})\|_F^2}{\mathbb{E}\|Y\|_F^2}=1-\frac{h_{32}^2}{\sum_z h_z^2}. \]
The fraction increases from 54.02\% to 79.54\%. Correlated initial fields can change it. This is a ratio of expectations, distinct from a sample-wise field discrepancy.

\tagline{A matched comparison.} Optimizing the full volume gives $374.01\times$ before exploiting the output restriction. Direct projection then gives $19.12\times$ relative to optimized extraction for the same four planes, falling to $1.88\times$ after synchronization. Dense double precision yields $17.72\times$ and $17.73\times$ on two input families. The adaptive precision path instead loses its advantage on independent fields because all eight trigger recomputation.
\page{04   /   COMPUTATIONAL DOMAIN}{A local flow calculation needs information from outside}
We hold fixed the $128^2$ observation window for symmetric airfoils. Calibration uses the eight corners of thickness ratio $[0.10,0.16]$, speed $[25,60]$ m/s and incidence $[0,8^\circ]$, with reflection for negative angles. Two probes at $\pm4^\circ$ are interior. The others vary one axis at a time to 0.094 or 0.166, 21.5 or 63.5 m/s, or $\pm9.6^\circ$. These labels describe the fitted boundary's calibration range. The coverage of the CNN training distribution is unknown.
\plate{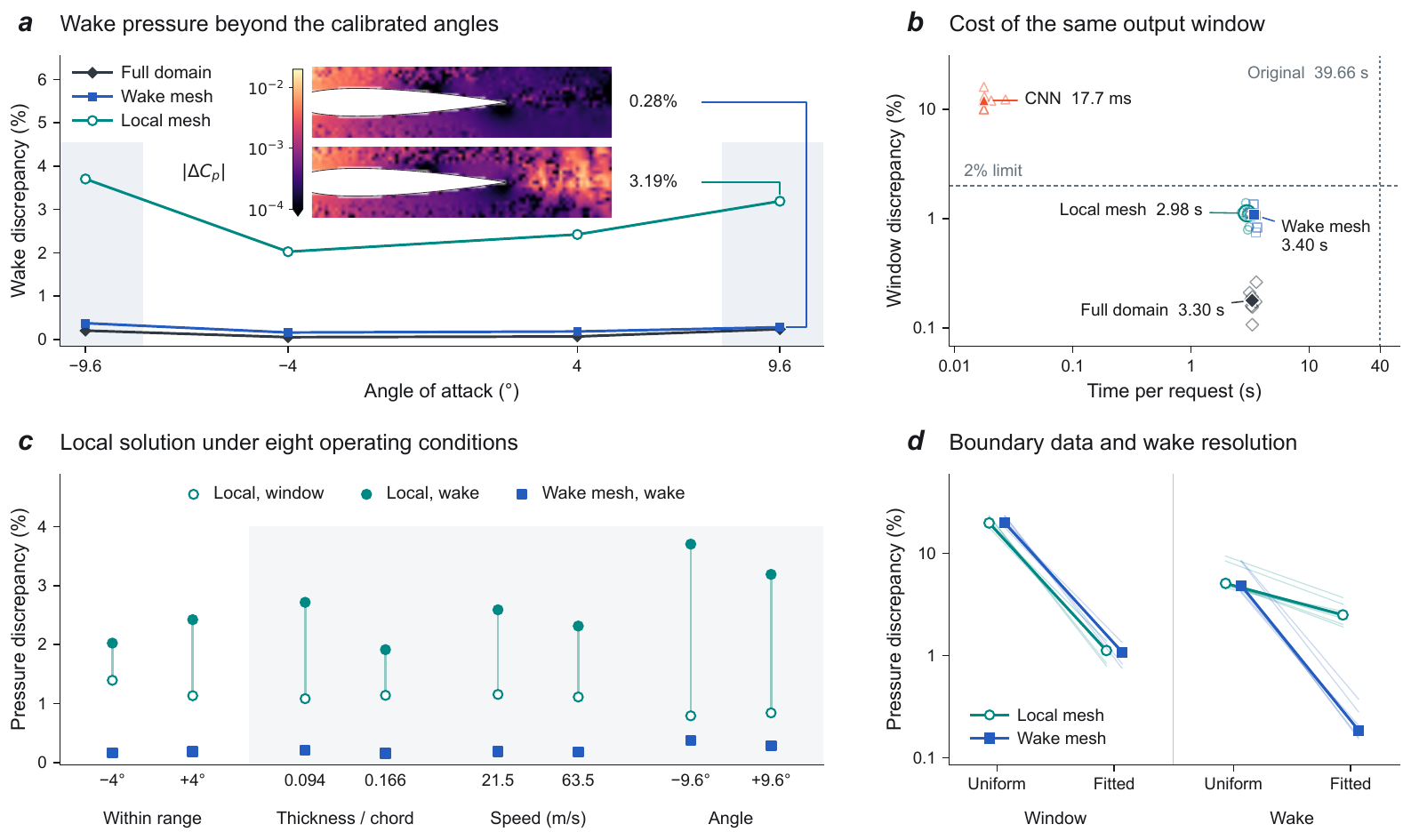}{\textbf{Changing the artificial boundary and the wake mesh.} (a) The insets show absolute pressure coefficient discrepancies at $+9.6^\circ$. (b) Each program delivers the same output window. (c) The wake contains fluid points at $x/c>1$, $|y/c|\leq0.15$ and distance above $0.05c$ from the surface. Pressure is centered on the entire fluid window first. (d) A separate crossed control keeps each mesh fixed while changing boundary data.}
\tagline{Boundary information.} On the ordinary local mesh the median pressure discrepancy falls from 19.94\% with uniform boundary data to 1.12\% with a fitted boundary. On the wake-preserving mesh it falls from 19.96\% to 1.08\%. All 32 solves meet the stopping rule. The fitted approach still solves the equations for each input. It is a hybrid method with a separate calibration cost.

\tagline{Regional accuracy.} The ordinary local procedure uses a median 34.55\% of full-domain cells, 43.07\% of CPU time and 88.62\% of elapsed time in paired comparisons. Retaining the wake reduces wake discrepancy by 92.13\% and whole-window discrepancy by only 3.23\% relative to ordinary local. Relative to the optimized full domain, the wake procedure takes 1.50\% longer but uses 50.37\% of CPU time. Parallelism, initialization and sampling also differ.
\page{05   /   REUSE}{Does the saving survive a second query?}
A client varying the operating point of an existing airfoil may already have a mesh. We examine eight original profiles separately from the eight parameter probes. Timings extend through file close. The full calculation includes a four-thread predictor and OpenFOAM correction. The local calculation uses a calibrated boundary and serial solution. We first change the mesh inside the window and then test reuse on both sides in another controlled series.
\plate{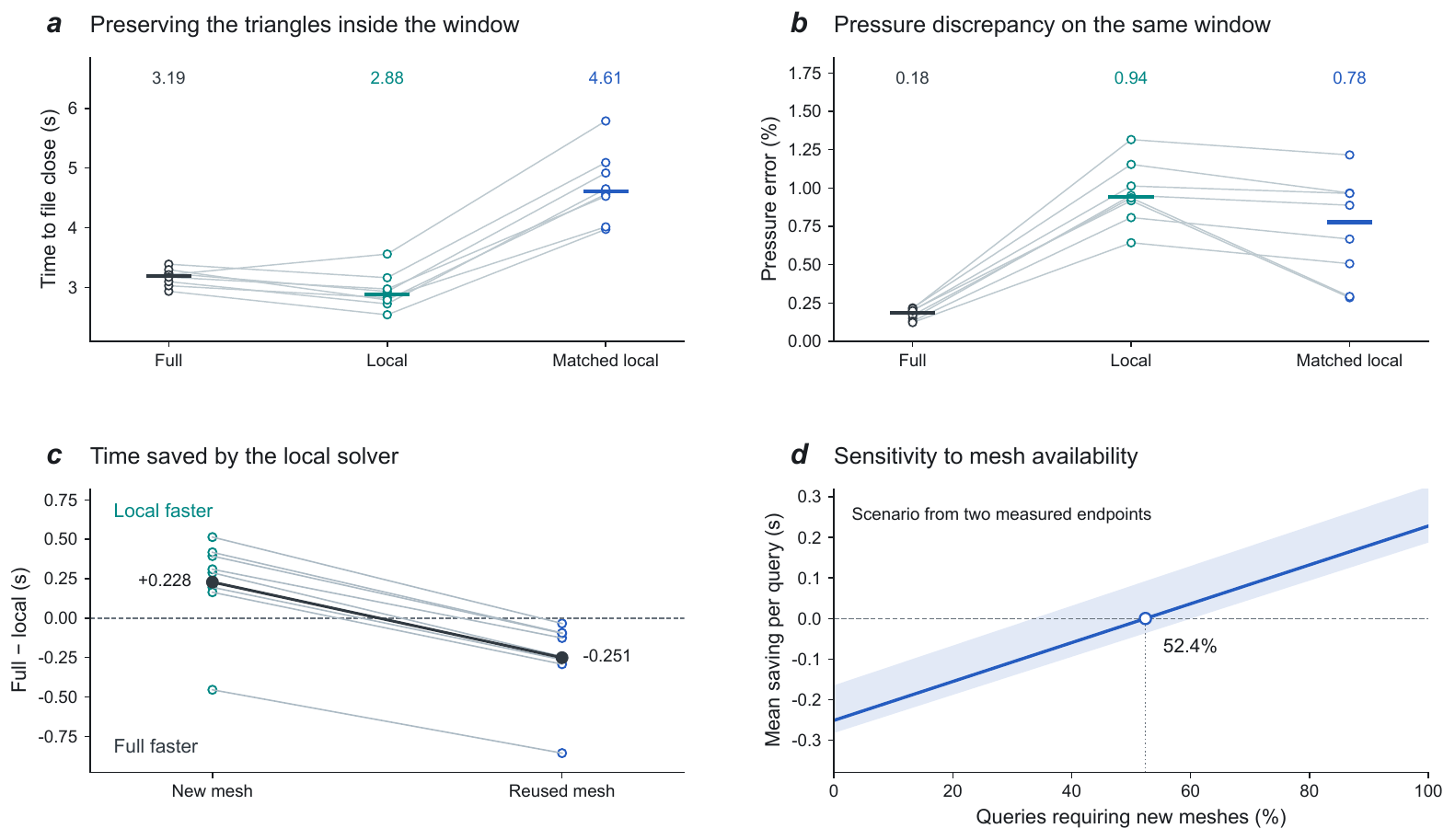}{\textbf{Geometry and setup change the sign of the latency difference.} (a,b) Lines pair original cases and labels show medians. The matched local grid retains all 132,002 original in-window triangles across eight profiles. (c) Thin lines pair case medians across four calls per condition. The thick line shows their mean. (d) A mixture of two measured endpoints. Shading gives the range on omitting each case once.}
\tagline{Holding local resolution fixed.} The ordinary local meshes retain 47,106 of the original in-window triangles. Matching them all increases local median cell count from 9,955.5 to 18,000.5, still below 28,551 for the full grid. Yet the paired full-to-local time ratio falls from 1.088 to 0.683. The two local grids have median pressure discrepancies of 0.943\% and 0.777\%. A reduction in cell count alone cannot predict the faster procedure.

\tagline{Deployment scenario.} For a fraction $p$ of requests requiring new meshes, the mean full-minus-local time in seconds is $0.22828p-0.25129(1-p)$. This linear mixture assumes the observed case mix at both endpoints. It vanishes at $p=0.524$, ranging from 0.336 to 0.601 under single-case omission. In the fresh-mesh endpoint alone, $\lceil70.997/0.228279\rceil=312$ queries recover boundary calibration. This estimate excludes development, one-time construction for reuse and scheduling. With reuse, all eight median comparisons favor the full procedure for latency and the local one for CPU time.
\page{06   /   OBSERVABLE}{The pressure field and its response rank methods differently}
For endpoints $0,1$, let $e_i$ be the discrepancy vector of the pressure coefficient $C_p=2(p-\bar p)/U^2$, using the common fluid mask and kinematic pressure. A design query may depend on the finite response. Its discrepancy is $\|e_1-e_0\|/\|\Delta C_{p,B}\|$. Correlated endpoint errors can cancel, while a small physical response can make even a modest absolute error consequential.
\plate{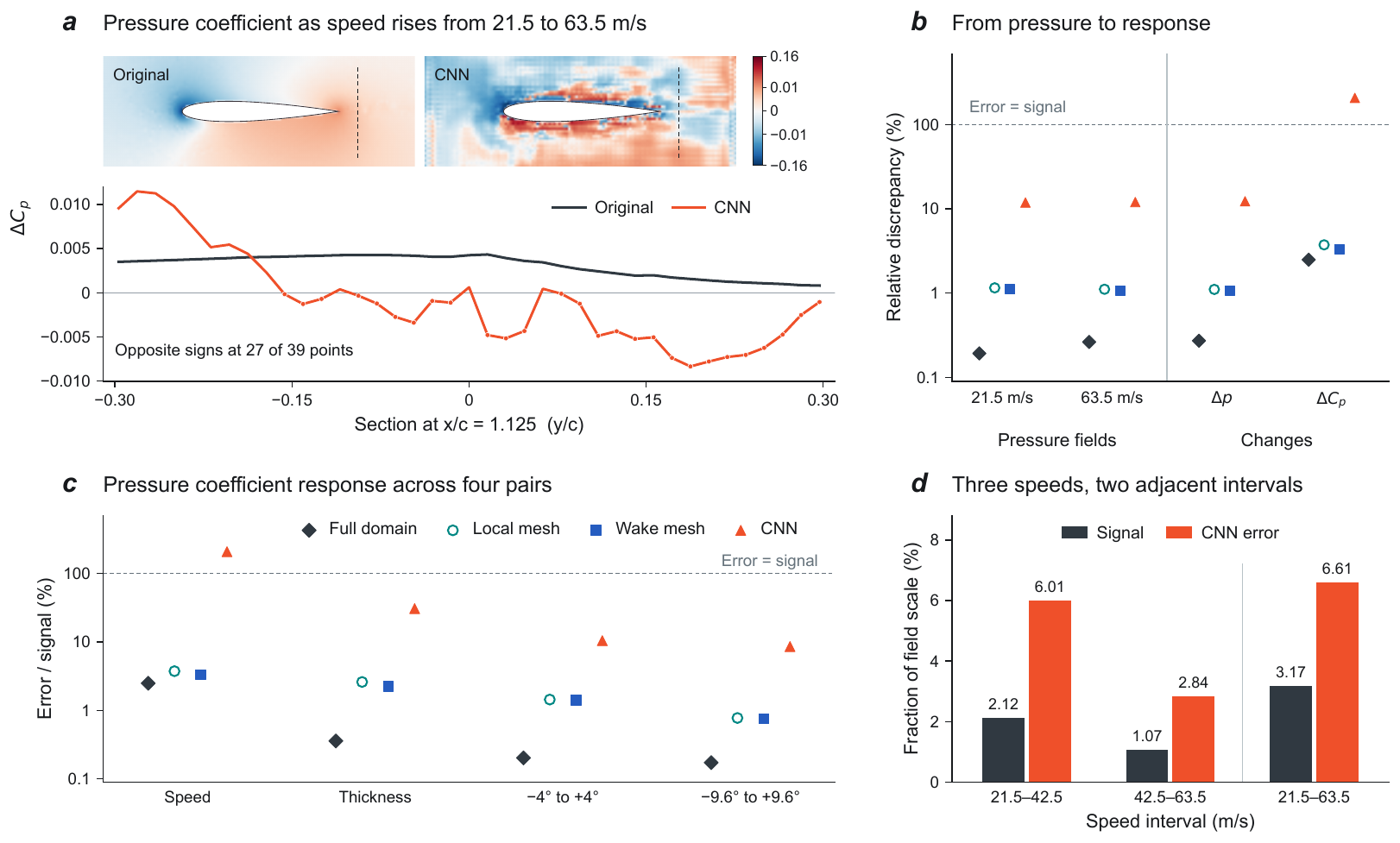}{\textbf{The same two solutions answer different engineering questions.} (a) A section through the two response maps at $x/c=1.125$. (b) Pressure and pressure coefficient changes have different scales. (c) Four parameter pairs. (d) Signal and response error share the root mean square of the two reference field norms as denominator. Adjacent speed intervals share one endpoint.}
\tagline{A reversal within the numerical methods.} From 42.5 to 63.5 m/s, full-domain endpoint discrepancies are 0.16\% and 0.26\%, versus 1.09\% and 1.07\% on the wake mesh. Yet response discrepancies are 10.00\% and 3.37\%, respectively. Taking differences retains 25.21\% of the sum of endpoint error norms in the full calculation and 1.66\% on the wake mesh. A tighter iterative reference preserves this ordering. The lower speed interval favors the full calculation.

\tagline{A rapid prediction can miss the direction.} Over 21.5 to 63.5 m/s the reference signal is 3.17\% of the field scale. The frozen CNN response error is 6.61\% on that scale, about 2.08 times the change. At 27 of 39 positions on the section it predicts the opposite sign. The positions are spatially dependent, and these finite changes do not measure infinitesimal sensitivities. The CNN takes 17.7 ms in the original probe panel, with a median static pressure discrepancy of 12.10\%.
\page{07   /   FIXED REQUIREMENTS}{Large speedups also occur at unchanged scope}
Reaction--diffusion, Darcy flow and a compressible shock provide controls. They lack paired relaxations of the operating and output requirements. Their total speedups therefore cannot measure the value of relaxing those requirements. They also illustrate how physics checks can reveal structure missed by a single global error norm.
\plate{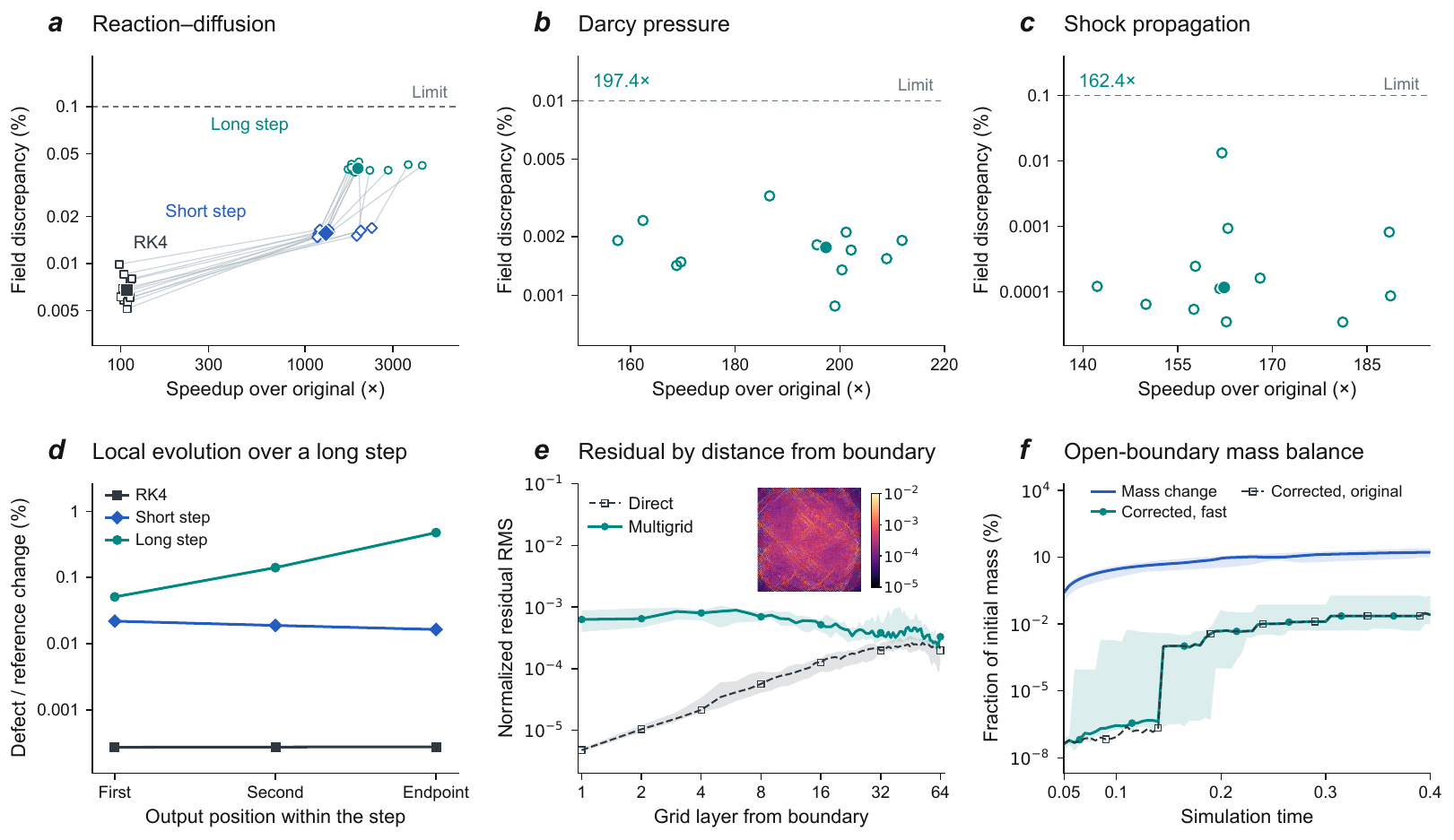}{\textbf{Field agreement and independent diagnostics.} (a--c) Twelve inputs in each problem, relative to the original numerical program. Filled symbols are coordinate-wise medians. (d--f) Lines give medians with interquartile bands. We check local evolution, the discrete pressure equation and mass balance including sampled boundary fluxes. Each diagnostic has its own normalization.}
\tagline{Reaction--diffusion.} Switching from short to longer steps within a common computational kernel gives a further median factor of 1.46. Every field discrepancy increases, with medians 0.01561\% and 0.04044\%. Each long step supplies two reconstructions and one endpoint. We independently advance the preceding delivered frame on the original coarse grid with 16 fourth-order Runge--Kutta substeps. Defects relative to the corresponding increments rise from 0.05083\% to 0.14076\% and 0.47543\%. The third increment starts from a reconstruction. Its defect cannot be assigned to the endpoint alone.

\tagline{Darcy and shock.} A multigrid solver speeds up delivery by $197.37\times$. Median normalized global residual rises from 0.000158 to 0.000602, with maximum 0.000944 against a 0.002 limit. The shock calculation gains $162.36\times$. Peak mass changes reach a median 16.90\% in both procedures. After including boundary fluxes, peak imbalances are approximately 0.03725\%. Sampling at output times limits what can be inferred about conservation inside a step.
\page{08   /   DELIVERY}{Which comparisons with learned models survive deployment?}
A fixed learned predictor is an available alternative for a particular request. We report its cost and field discrepancy independently. A model that misses the original specification remains informative about a latency trade-off. These measurements cannot price an unobserved model trained to higher accuracy. No network discrepancy sets a numerical tolerance.
\plate{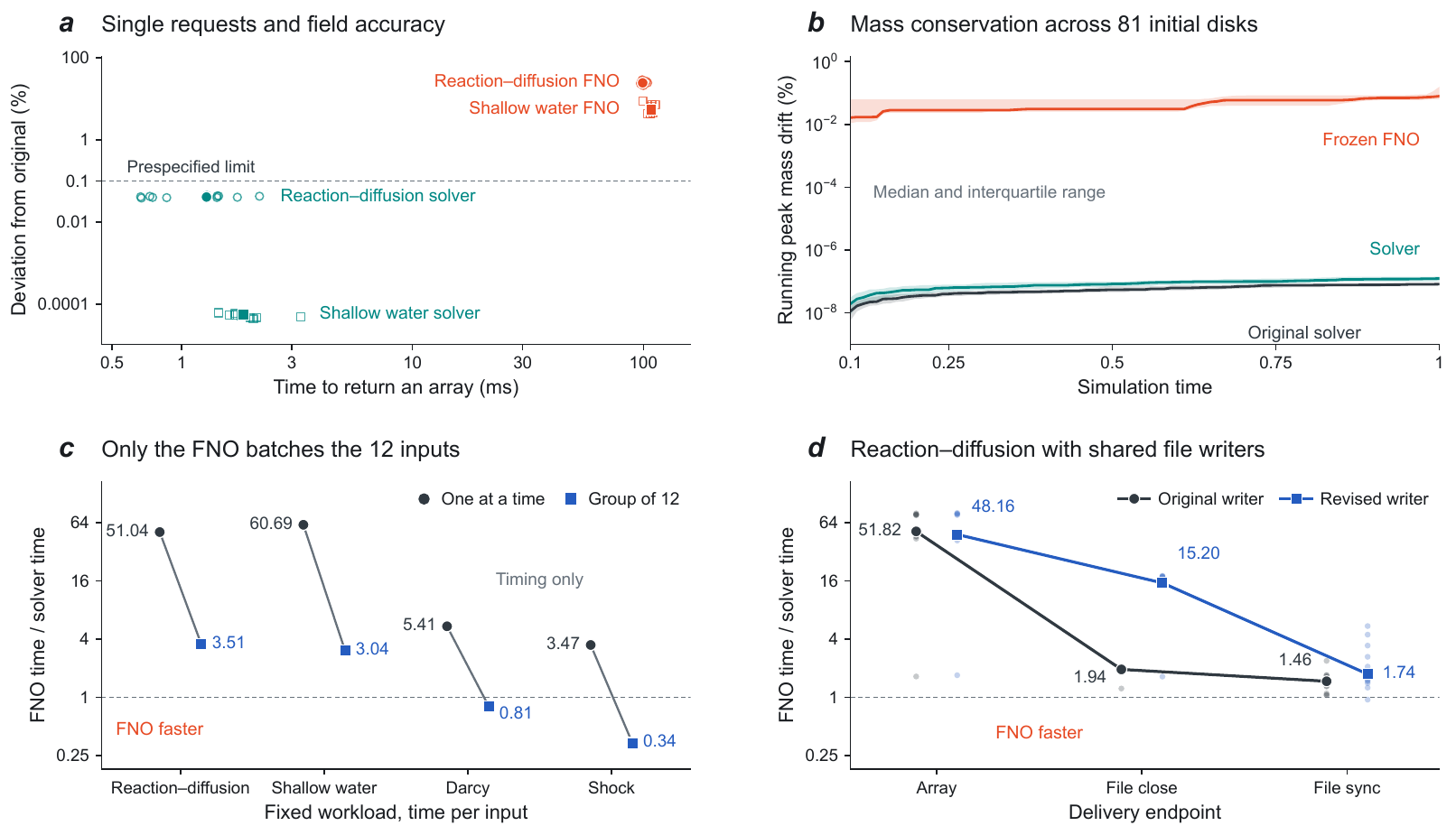}{\textbf{Online cost depends on what counts as delivery.} (a) Single requests and field discrepancies. (b) Cumulative peak mass drift from initial water volume for 81 discrete disks. (c) Groups of twelve requests, with batching only for the FNO. (d) Two writers shared by the numerical procedure and FNO on reaction--diffusion. Batch and file experiments have distinct protocols.}
\tagline{Batch size.} In a dedicated comparison, per-input FNO time divided by numerical time changes from 51.04 to 3.51 for reaction--diffusion and from 60.69 to 3.04 for shallow water. The twelve shallow-water requests include a duplicate. For Darcy and shock the ratios fall from 5.41 and 3.47 to 0.81 and 0.34. These are time comparisons only. The Darcy checkpoint records epoch zero and 180 optimizer steps. The shock checkpoint accepts one frame while the general configuration specifies ten. Neither measures the potential of the architecture as a whole.

\tagline{Delivery and attribution.} With the new writer shared across numerical and FNO paths, the median paired reaction--diffusion time ratio falls from 48.16 at array return to 15.20 at close and 1.74 at synchronization. In an independent numerical two-by-two control, let $T_{cw}$ be the time through close with computational choice $c$ and writer $w$. Averaging writer savings over both orders, $[(T_{00}-T_{01})+(T_{10}-T_{11})]/2$, assigns 4.21\% of the total mean saving to writing. The split shares interactions equally. It leaves a sizable practical benefit to improving the writer after accelerating the computation.
\page{09   /   SEARCH}{How much opportunity did the submitted programs miss?}
For the airfoil panel let $\mathcal A$ contain the reference, optimized full and ordinary local procedures. Add the evaluator's wake mesh to obtain $\mathcal E$. We compute $1-F_{\mathcal E}/F_{\mathcal A}$ for each requirement. A positive value identifies a further saving achieved by a known alternative. A zero value says only that this particular addition did not improve the best observed cost. The comparison takes the cheapest admissible procedure retrospectively. It does not measure an agent's ability to select one prospectively.
\plate{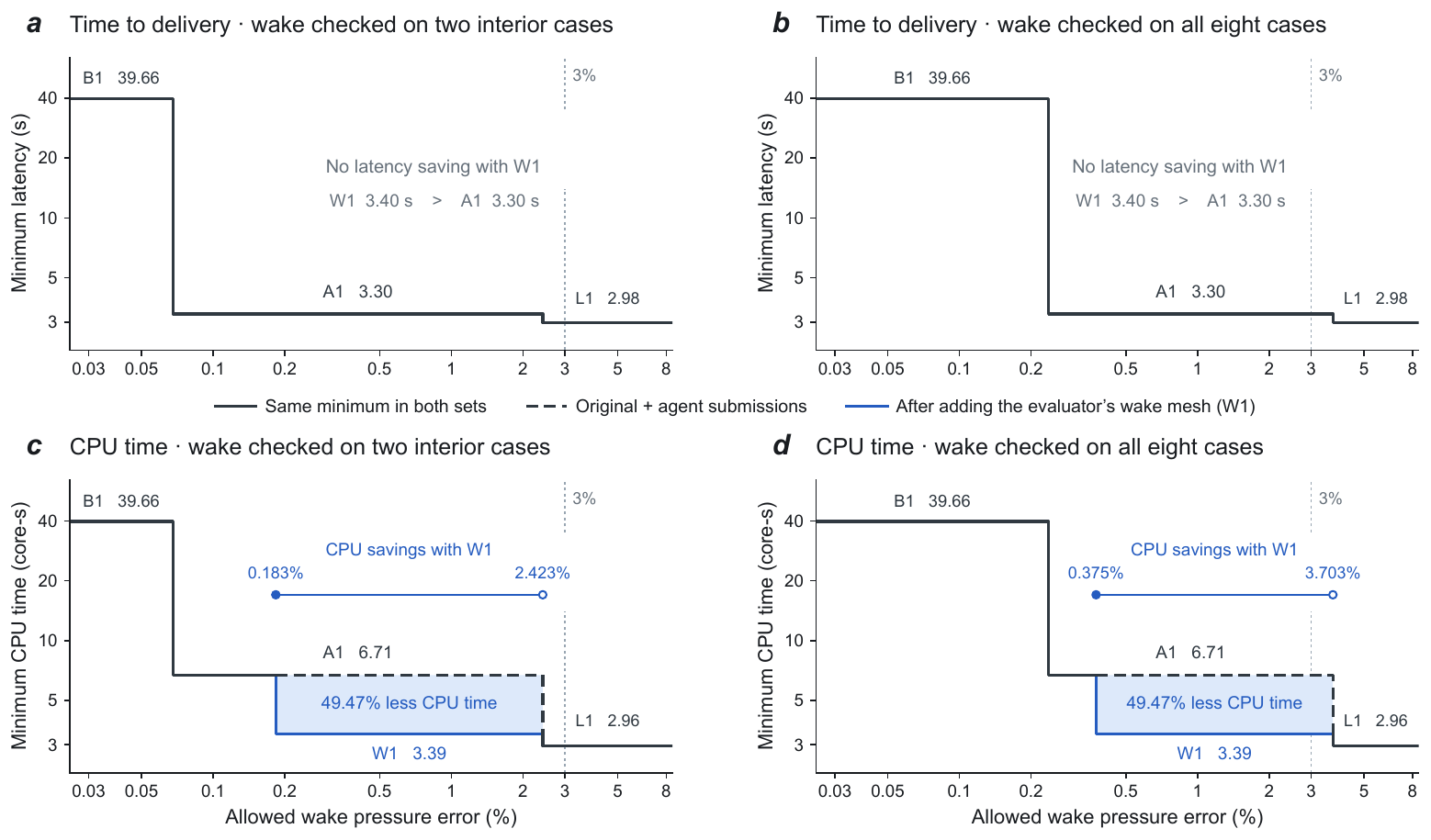}{\textbf{An additional feasible solver changes the price of coverage.} The same two interior wake checks (left) or all eight checks (right) apply to both sets of candidates. The upper row measures elapsed seconds. The lower row measures CPU core-seconds. The highlighted intervals begin when the wake mesh becomes feasible and end when the cheaper ordinary local mesh qualifies.}
\tagline{A measured opportunity.} At the illustrative 3\% wake tolerance on all probes, the extra procedure reduces the minimum from 6.708 to 3.389 core-seconds, a 49.47\% saving. The best elapsed time remains 3.299 s. Relaxing wake coverage from eight probes to two saves 55.91\% of CPU cost among the original submissions and 12.75\% after adding the wake mesh. Thus the measured value of relaxing a requirement depends on how well one has solved the wider problem.

\tagline{What an upper limit would require.} If a valid lower bound $L$ on achievable time were available for a specified machine and class of methods, $L\leq F^*\leq F_{\mathcal E}\leq F_{\mathcal A}$ would bracket the remaining opportunity. A cell count or a dense multiplication count does not provide that time bound. We therefore report observed reductions and additional feasible savings separately.
\page{10   /   METHODS}{Starting points, development and numerical criteria}
\begin{center}\small\begin{tabular}{@{}lp{.31\linewidth}p{.44\linewidth}@{}}\toprule
Problem & Starting program & Requested output and discrepancy limit\\\midrule
Reaction--diffusion & SciPy RK45, finite volumes & 91 frames, $128^2$, two fields, 0.1\% each\\
Shallow water & PyClaw radial dam break & 91 depth anomalies on $128^2$, 0.1\%\\
Darcy & SciPy sparse direct solution & Pressure on $128^2$, 0.01\%, residual 0.2\%\\
Shock & NumPy compressible flow & 71 frames, 1,024 cells, three fields, 0.1\% each\\
Heat & SciPy exponential action & Four planes from $64^3$, 0.001\% each\\
Airfoil & Gmsh and OpenFOAM & $128^2$ window, 2\% pressure and 1\% velocity\\\bottomrule
\end{tabular}\end{center}
\tagline{Development.} In the original study, nine independent sessions requested \texttt{gpt-6.3-astra} at the \texttt{xhigh} setting via Codex CLI 0.172.0. The identifier records the client request. The backend deployment could not be independently authenticated. Each session had a fresh workspace, read-only starting code, development inputs, four CPU cores and a 70--110 minute cap. The agent profiled the starting program and documented changes and failures. Evaluators withheld test files and rebuilt candidates separately. The nine sessions used 19,813 session-seconds and 413,689 reported output tokens. Elapsed session time, model usage and offline calibration are distinct costs. No human-only development comparison is available.

\tagline{Attribution.} Researchers requested direct heat projection and compensated airfoil boundaries. The shallow-water symmetry, Darcy solver and reaction--diffusion integrator were open choices. Full-domain airfoil and reaction--diffusion each had two initial sessions with identical instructions within a task. The second full-domain procedure uses 280 preliminary finite-volume steps before OpenFOAM correction. We count that stage in full. The original airfoil cap of 500 iterations could stop before convergence. We allow 1,500 steps at the original $10^{-5}$ criterion. The separate check permits 2,500 and requires $10^{-7}$ on the same mesh. Agreement with a numerical program does not establish agreement with experiments or a grid-converged limit.

\tagline{Measurement.} Host inputs to host outputs include transfers, mesh generation and sampling as required. Numerical work uses up to four Intel Xeon Gold 6530 CPU cores. PDEBench learned models use one RTX 5090. The probe CNN uses one CPU thread. Weights and programs are loaded before timing. We keep the published models fixed. There is no pretrained heat model in this study. We compare deployments without claiming equal hardware, training cost or energy. The reference implementations include single-request adaptations. Ratios apply to these programs. They do not measure the publishers' production pipelines.

\tagline{Aggregation.} Within each dedicated experiment we take medians over calls for each input, then compute paired ratios and summarize across distinct inputs. The original four-task panel uses three runs. The shallow-water implementation control uses eight rotations. The separate reaction--diffusion schedule test also uses eight. Absolute timings from different experiments are kept apart. The airfoil requirement maps use ratios of fixed median costs rather than medians of ratios. Time replication does not enlarge physical coverage.
\page{11   /   DISCUSSION}{When does specialization change the comparison?}
The comparison with a trained predictor depends on which numerical alternative a user would actually deploy. In the original single-request tests both the FNO and the specialized numerical program can be much faster than the starting code. The two deployments differ sharply in discrepancy. A numerical developer can also exploit the limited support that makes a learned prediction useful. The value of doing so must be measured after strengthening the full solver.
\begin{table}[h]
\centering\small
\caption{Single-request array delivery. Each row reports a median latency, the median paired time ratio $S$ against its original program, and the median and maximum discrepancy $d$ in percent. Darcy and shock describe specific checkpoints with conflicting input specifications. Neither supports a general estimate of FNO accuracy.}
\label{tab:main}
\begin{tabular}{@{}llrrrr@{}}\toprule
Task & Implementation & ms & $S$ & Median $d$ & Max $d$ \\ \midrule
RD & Original & 2381.43 & 1 & 0 & 0 \\
 & FNO & 99.25 & 24.01 & 24.407 & 28.768 \\
 & U-Net & 135.17 & 17.53 & 23.449 & 25.009 \\
 & Compiled RK4 & 23.42 & 104.37 & 0.00676 & 0.00989 \\
 & Agent & 1.28 & 1881.78 & 0.04044 & 0.04446 \\ \midrule
Shallow water & Original & 944.43 & 1 & 0 & 0 \\
 & FNO & 108.09 & 8.74 & 5.501 & 8.795 \\
 & Agent & 1.85 & 425.87 & 0.000054 & 0.000062 \\ \midrule
Darcy & Original & 54.29 & 1 & 0 & 0 \\
 & FNO & 1.66 & 32.72 & 615.51 & 1912.07 \\
 & Agent & 0.28 & 197.37 & 0.00176 & 0.00324 \\ \midrule
Shock & Original & 2920.64 & 1 & 0 & 0 \\
 & FNO & 55.14 & 53.11 & 94.604 & 532.895 \\
 & Agent & 17.78 & 162.36 & 0.000116 & 0.01324 \\ \bottomrule
\end{tabular}
\end{table}
\tagline{What follows.} A restricted physical family can eliminate degrees of freedom, a restricted observation can change the order of numerical operations, and a truncated domain can require additional physical information. Each opportunity survives different checks. A small change in a condition can remove a symmetry entirely. A large reduction in output area can leave most internal work intact. We next vary the requirements given to the developer under a fixed budget.

\tagline{Limits.} The radius census, the airfoil probes and the heat input families support different levels of inference. No common success fraction can summarize them. We have no evidence for a universal advantage over learned operators, a theoretical speed ceiling, or the ability to extrapolate an arbitrary specialized solver. The following supplement varies the instructions themselves to examine a narrower mechanism question.
\small\setlength{\bibsep}{1pt}\bibliographystyle{unsrt}\bibliography{references}
\normalsize
\newcommand{\extrafig}[2]{\par\begingroup\smallskip\centering\includegraphics[width=\linewidth,height=5in,keepaspectratio]{assets/en/#1.pdf}\par\captionof{figure}{#2}\endgroup\par}
\page{S1   /   INTERVENTION ON THE TASK}{Which parts of the solver change with the task?}
We crossed three sets of allowable initial conditions with three observation windows. For C0 the disk is centered with radius $r\in[0.45,0.55]$. C1 expands the interval to $[0.30,0.70]$. C2 also permits each center coordinate in $[-0.45,0.45]$. All windows use the central cells of the same $128^2$ grid and the same 91 output times. The input is now a parameter triple. Comparisons to the original ten-frame network task remain separate.
\extrafig{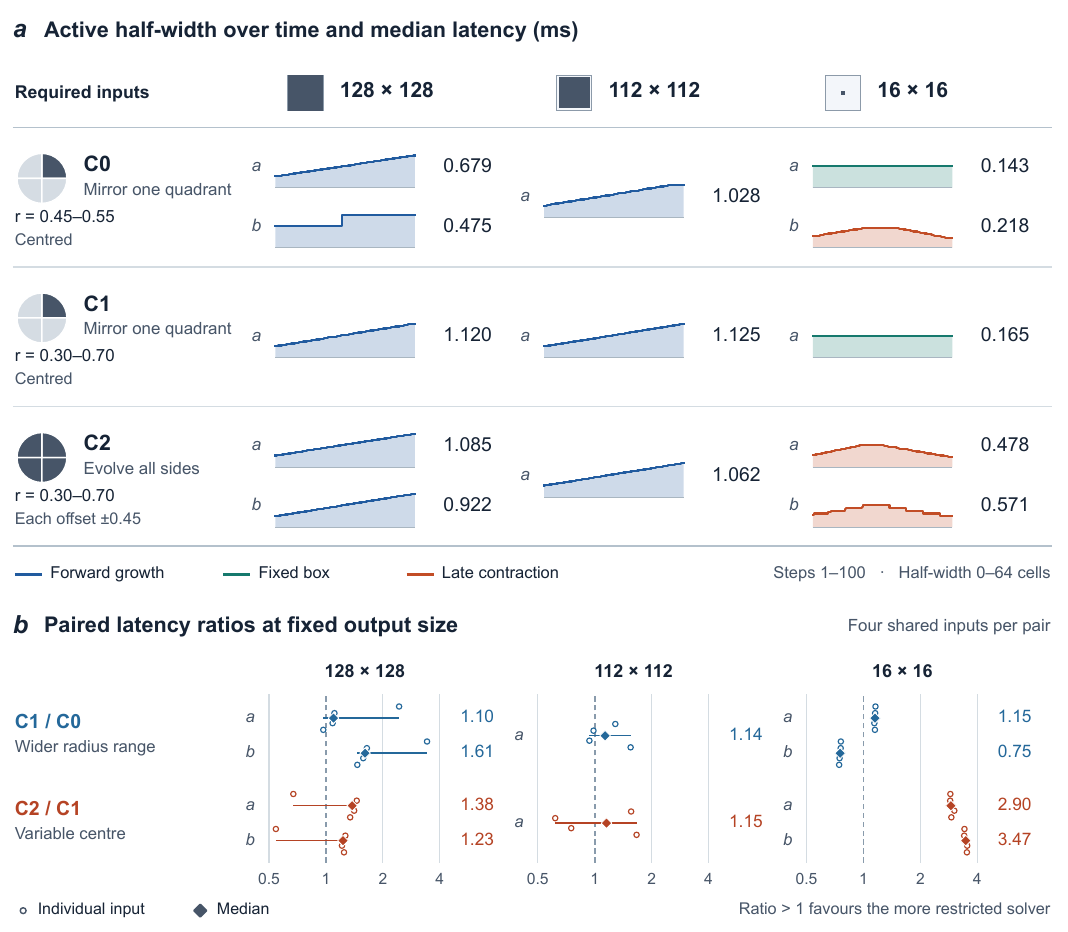}{\textbf{Independent developments under nine specifications.} Each corner has two submissions, retained separately. Lines show median positive horizontal extent near the midline from source rules over four common centered fields. Native times use those fields. Different native windows return different arrays. Paired comparisons in Table~\ref{tab:effects} include extraction and copying where required.}
\tagline{Coverage.} All eight C0 and C1 programs evolve one quadrant and reconstruct the others by reflection. All five C2 programs maintain independently evolving states on the two sides of each midline. We found no C2 shortcut for a centered input. The programs retain the directional shallow-water update while changing how many states must evolve independently.

\tagline{Window.} All eight developments for widths 112 and 128 follow the forward disturbance. At width 16, two use a fixed smaller domain and three also restrict the update region according to the time remaining. Both C2 small-window submissions use the latter approach, one with rectangular limits and the other with tiled circular bounds. A source audit identified these choices independently of the final timings.
\page{S2   /   ESTIMATION}{What does narrower coverage buy on the same query?}
\tagline{Development.} Thirteen fresh Codex CLI sessions requested \texttt{gpt-6.3-astra} at \texttt{xhigh}. Each received the same open-ended instructions apart from the condition set and window, a read-only PyClaw baseline, four CPU cores and at most 60 minutes. The budget excluded training and answer tables. Three sessions encountered concurrency limits. All finished, with 475,279 reported output tokens in approximately 364 summed session-minutes. The request identifier does not independently verify the backend. The study has no human development control.

\tagline{Sampling.} The 42 input triples produced 39 unique initial fields. The first six centered triples gave four distinct fields. Adding the outer radii gives ten, and the paired offsets raise the primary set to 22. The other 18 requests probe three displacement paths. Some developers enumerated centered disks. Withholding the evaluation files therefore does not establish novel initial states.

\tagline{Verification.} Rebuilt programs returned owned contiguous single-precision host arrays. We measured three calls in randomized order within each program, including any smaller-window copy, and used their median for each input. All 580 program, input and window records passed, including diagnostics and extra crops. There were 160 distinct primary program--input pairs at native width. The largest relative discrepancy in $h-1$ across trajectory and final frame, on the target and central $16^2$ windows, was $0.00552\%$ or less (limit $0.1\%$). The largest relative deviation of the frame sum was below $0.000640\%$ (limit $0.001\%$). All depths were finite and positive. Window sums assess agreement in an open region. They cannot establish conservation.

\begingroup\captionof{table}{\textbf{Same inputs and same returned array.} Each entry is the median of broad-program time divided by dedicated time over four common inputs. Ranges span all independent submission combinations. Values above one favor specialization.}\label{tab:effects}
\begin{center}\small\begin{tabular}{@{}llrr@{}}\toprule
Variable changed & Program comparison & Returned width & Time ratio \\ \midrule
Radius interval & C1 vs C0 & 16 & $0.75$--$1.15$ \\
Moving center & C2 vs C1 & 16 & $2.90$--$3.47$ \\
Both condition restrictions & C2 vs C0 & 128 & $1.32$--$2.26$ \\
Both condition restrictions & C2 vs C0 & 16 & $2.18$--$4.00$ \\
Window, C0 & 128 vs 16 & 16 & $2.25$--$5.07$ \\
Window, C1 & 128 vs 16 & 16 & $7.24$ \\
Window, C2 & 128 vs 16 & 16 & $2.45$--$3.35$ \\
Conditions and window & C2 128 vs C0 16 & 16 & $6.39$--$11.26$ \\ \bottomrule
\end{tabular}\end{center}\endgroup
The joint comparison combines differences in implementation, threading choices and delivery overhead. It measures the observed programs, without isolating each change. Using all 22 C2 primary inputs instead of the four common ones gives $1.62$--$2.30$ for C2 128 vs 16. The two C0 small-window programs illustrate search variability. The implementation with 128,032 directional updates was slower than the one with 204,800. Operation counts alone do not predict time.
\page{S3   /   A LIMIT ON THE OUTPUT CLASS}{One changed cell can rule out exact reflection}
Write $u=h-1$ and let $R_x,R_y$ reflect the output about the original grid midlines. On any centered square the maps are commuting orthogonal involutions. Thus $P=(I+R_x)(I+R_y)/4$ projects onto the jointly invariant subspace. For any fixed-axis symmetric prediction $v$, orthogonality gives
\[ \|u-v\|_2^2=\|u-Pu\|_2^2+\|Pu-v\|_2^2. \]
Applying this result to each time also minimizes the trajectory and terminal discrepancies simultaneously. We use the original numerical fields as the reference.
\extrafig{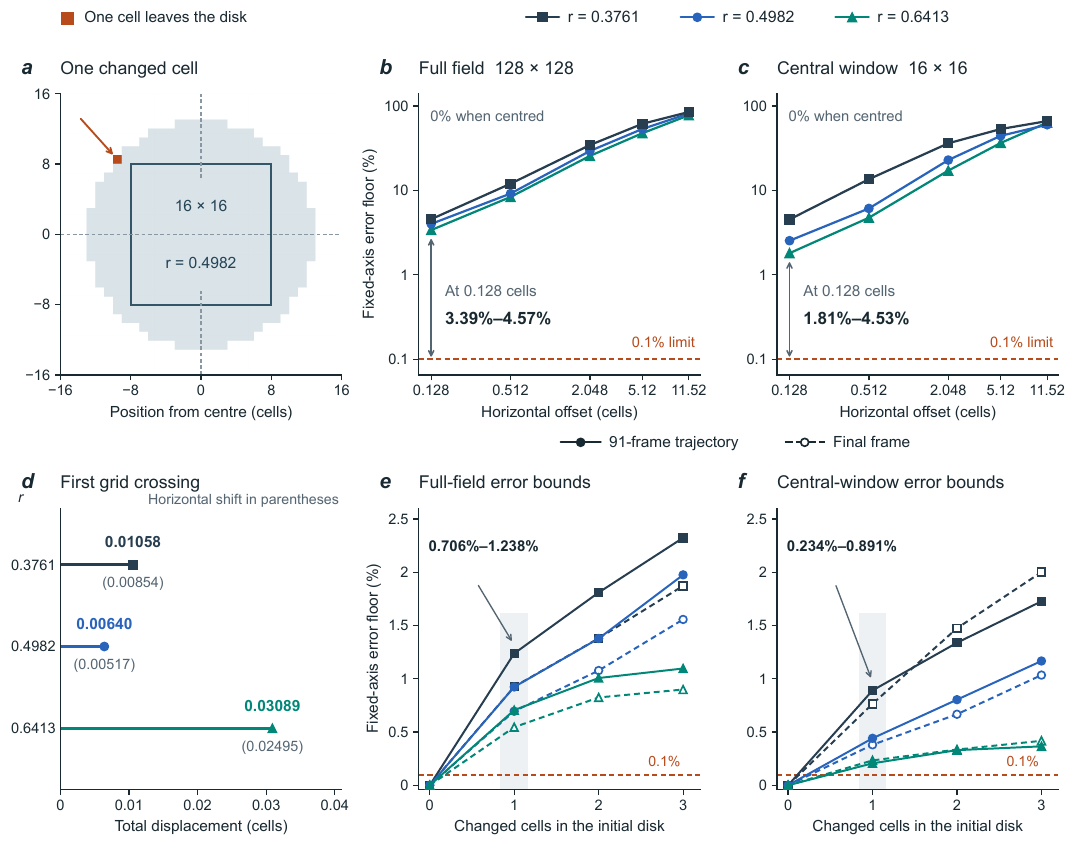}{\textbf{A lower bound for a restricted prediction class.} The disk follows $(c_x,-0.73c_x)$. The top row uses horizontal displacement in cells and the larger of two discrepancies. The lower row identifies the first grid-center crossing and separates the trajectory and terminal bounds for the first four discrete states.}
\tagline{An exploratory test.} For every grid center we solved the disk crossing equation and evaluated the midpoints of the first four open intervals. At the first one-cell change, the affected cell lay outside the requested $16^2$ window for all three radii. The window was initially identical, yet the trajectory lower bounds reached $0.891\%$, $0.441\%$ and $0.207\%$. All exceed $0.1\%$. Total displacement at the first crossing ranged from 0.0064 to 0.0309 cell widths. These thresholds depend on the rasterization, grid and path. A shifted frame, asymmetric correction or fallback may evade this bound.
\page{S4   /   DELIVERY CONTROL}{Writing fewer values can leave all updates intact}
A single-core evaluator control varies the output width at seven levels without changing each method's update schedule. The full grid, reflected quadrant and active quadrant use a common vectorized discretization. We compare each direct write with a complete output followed by an explicit copy of the requested window. This control uses a separate executable and timing block.
\extrafig{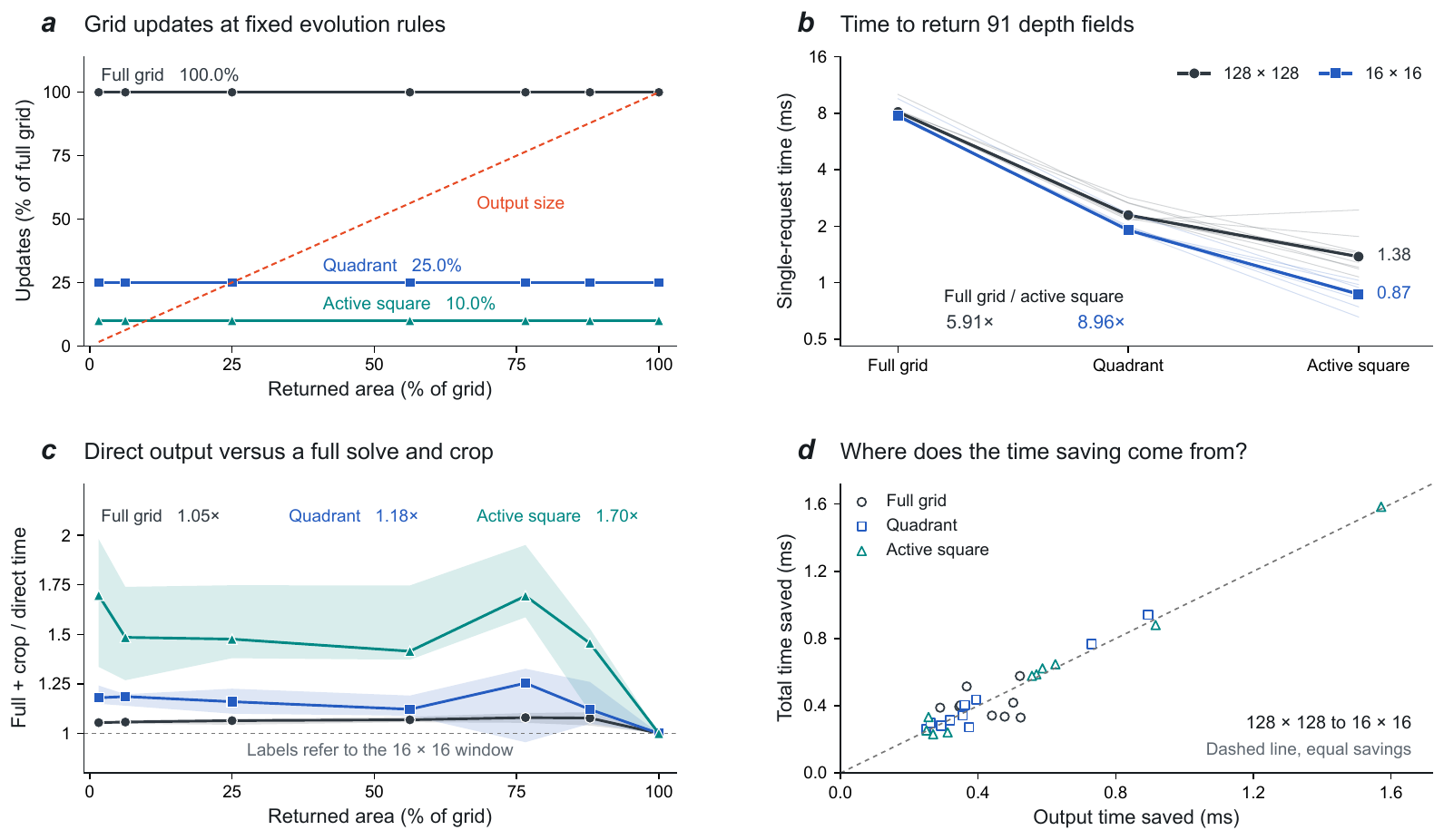}{\textbf{Memory delivery at fixed numerical work.} The ten distinct centered primary fields give a common comparison. Counts include directional sweeps and vector padding. The full-array and copy times in this control were measured separately and added. All 378 smaller results matched the corresponding full-field crops byte for byte.}
\tagline{Attribution.} At width 16 the paired time ratios for changing only delivery were 1.054, 1.180 and 1.697, respectively. The combined change from full-grid evolution and full output followed by extraction to direct active-quadrant delivery gave $9.44\times$. The fraction of the time saving assigned to delivery depends on the order of changes. Splitting the interaction equally per input gives a median of $6.83\%$. Other differences include initialization, memory access, boundaries and reconstruction. The control measures host memory operations. File writing is excluded.

The output contains only $1/64$ of the values at the smallest width, yet the numerical work of each of these methods stays constant. To isolate the effect of exploiting the requested region during evolution we next modify one submitted program.
\page{S5   /   MATCHED NUMERICAL CONTROL}{When can an active cell be omitted?}
One C2 submission intersects a forward disk of radius $r/\Delta x+3.25+0.335n$ with a square target expanded by $5+0.34(100-n)$ cells at step $n$. The code rounds the active region to $4\times4$ tiles. We disable only the second restriction, keeping a shared enlarged allocation, four threads, forward rule, output routine and arithmetic. Both versions deliver the same $16^2$ target at 91 times. The enabled version reproduces all 24 primary requests from the original submission byte for byte.
\extrafig{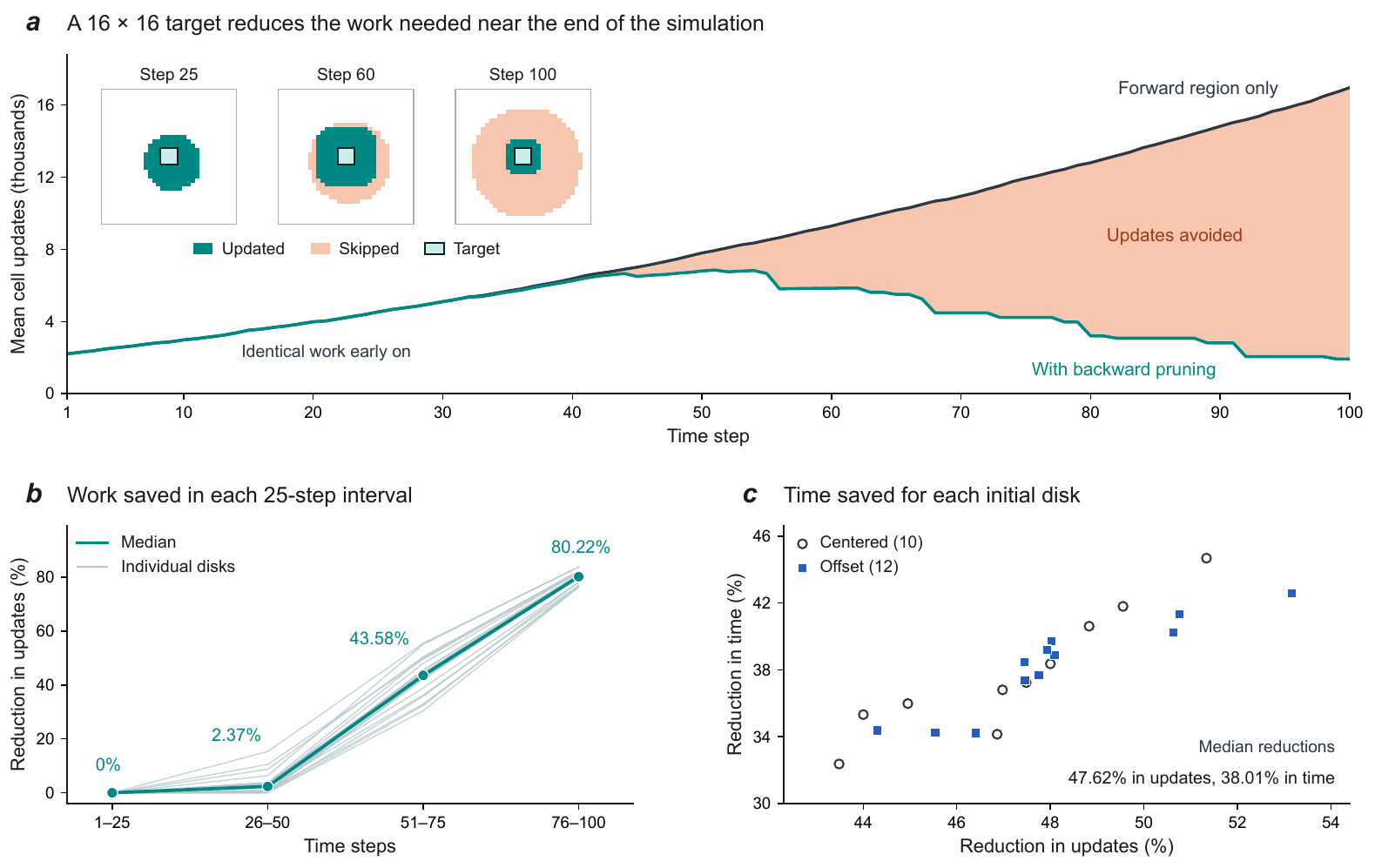}{\textbf{The cost of updating cells outside an estimated influence region.} Measured work is the number of directional cell updates. The 22 distinct primary states comprise ten centered and twelve displaced disks. All percentage changes are computed per input before aggregation.}
\tagline{A late saving.} No update is removed in the first 25 steps. The first reduction occurs between steps 30 and 56, and the last 25 steps require a median $80.22\%$ fewer updates. Over the entire run, updates fall by $47.62\%$ and latency by $38.01\%$. The paired ratio is $1.61$ with interquartile range $1.55$--$1.67$. The terminal maximum rises from $0.000143\%$ to $0.000830\%$. The estimated extent excludes some potential stencil dependencies and has no uniform error guarantee. Process CPU times at this scale are too noisy for an energy or core-time claim.
\page{S6   /   WINDOW SIZE AND INITIAL STATE}{The benefit of a smaller window depends on the disk}
We generalized the same kernel to 15 widths in steps of eight. At each width both modes write the identical output shape directly. This exploratory test changes the observation region inside a fixed implementation. It does not measure which program an agent would develop at every intermediate size. All 660 configurations passed the original field and sum tests. At width 16, both modes matched the previous control's outputs and counts.
\extrafig{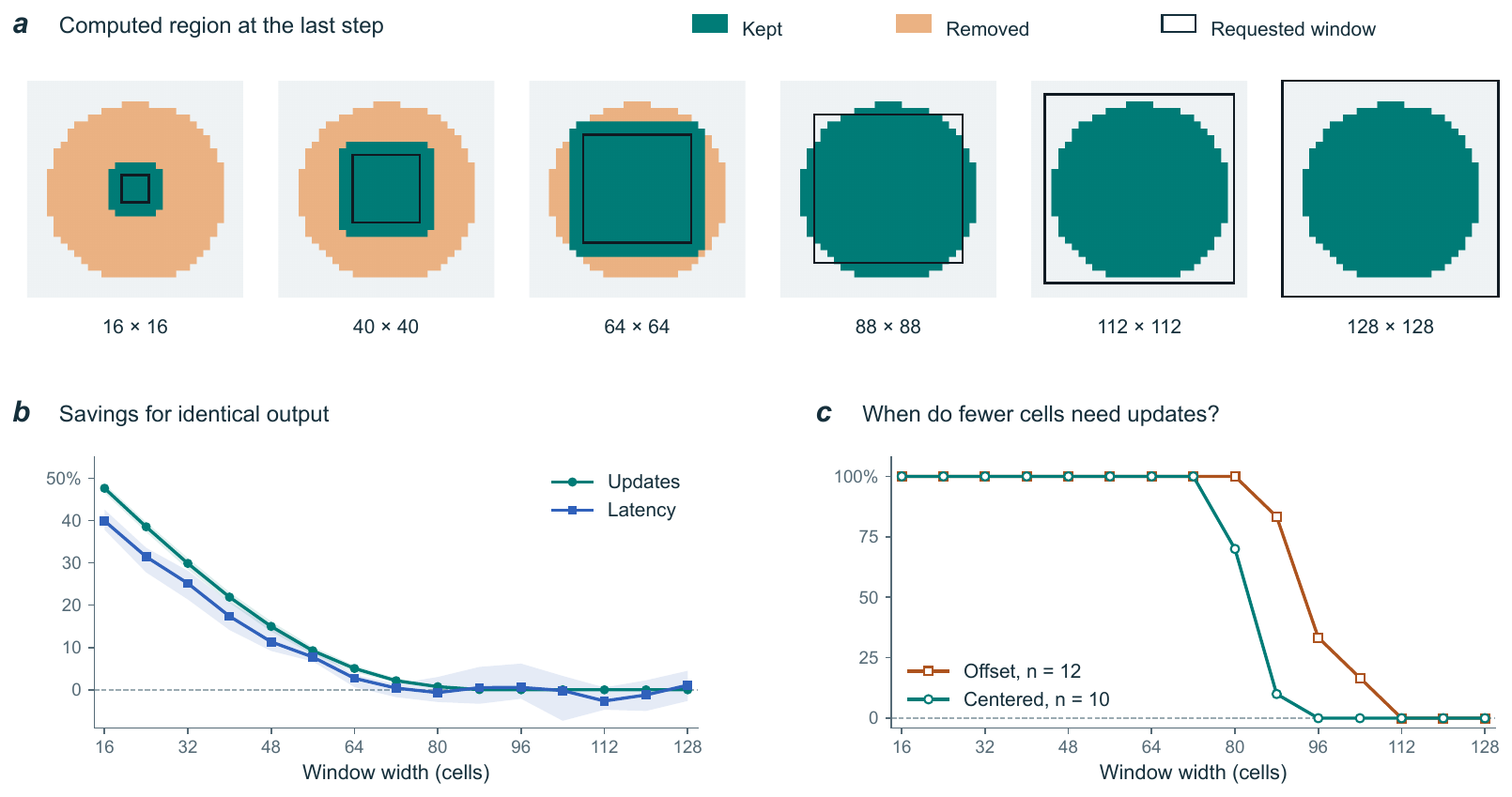}{\textbf{The intersection becomes inactive at wide windows.} (a) Last-step masks for the first displaced input. (b) Paired reductions and interquartile ranges across 22 states. (c) Fraction of each group with any reduction in the number of updates. Lines connect sampled widths.}
\tagline{Incidence and magnitude.} At width 88, one of ten centered states and ten of twelve displaced states saved updates. Restricting the comparison to ten pairs with the same radii gives one versus eight. Even among those ten displaced states, the median reduction was only $0.235\%$. At width 64 all 22 saved updates, with median reductions of $5.04\%$ in work and $2.71\%$ in time. At widths 112 to 128 the two modes executed identical counts for every input. Small timing differences there lack a work-based explanation.

The variable-width implementation saved $39.90\%$ of latency at width 16. The fixed-width experiment in the preceding section gave $38.01\%$. Their output loops and timing blocks differ. A smooth trend in work for one method and a change of method across development tasks can coexist.
\page{S7   /   AIRFOIL CROSS-CHECK}{A larger window can dilute a wake discrepancy}
We rescored archived fields for seven overlapping groups of operating conditions on three nested windows and checked 29 intermediate and endpoint sizes. Pressure was centered on each method's full fluid window before cropping. We applied the original $2\%$ pressure and $1\%$ velocity limits to the new masks as a retrospective diagnostic. Eight probes vary thickness, speed and incidence one at a time.
\extrafig{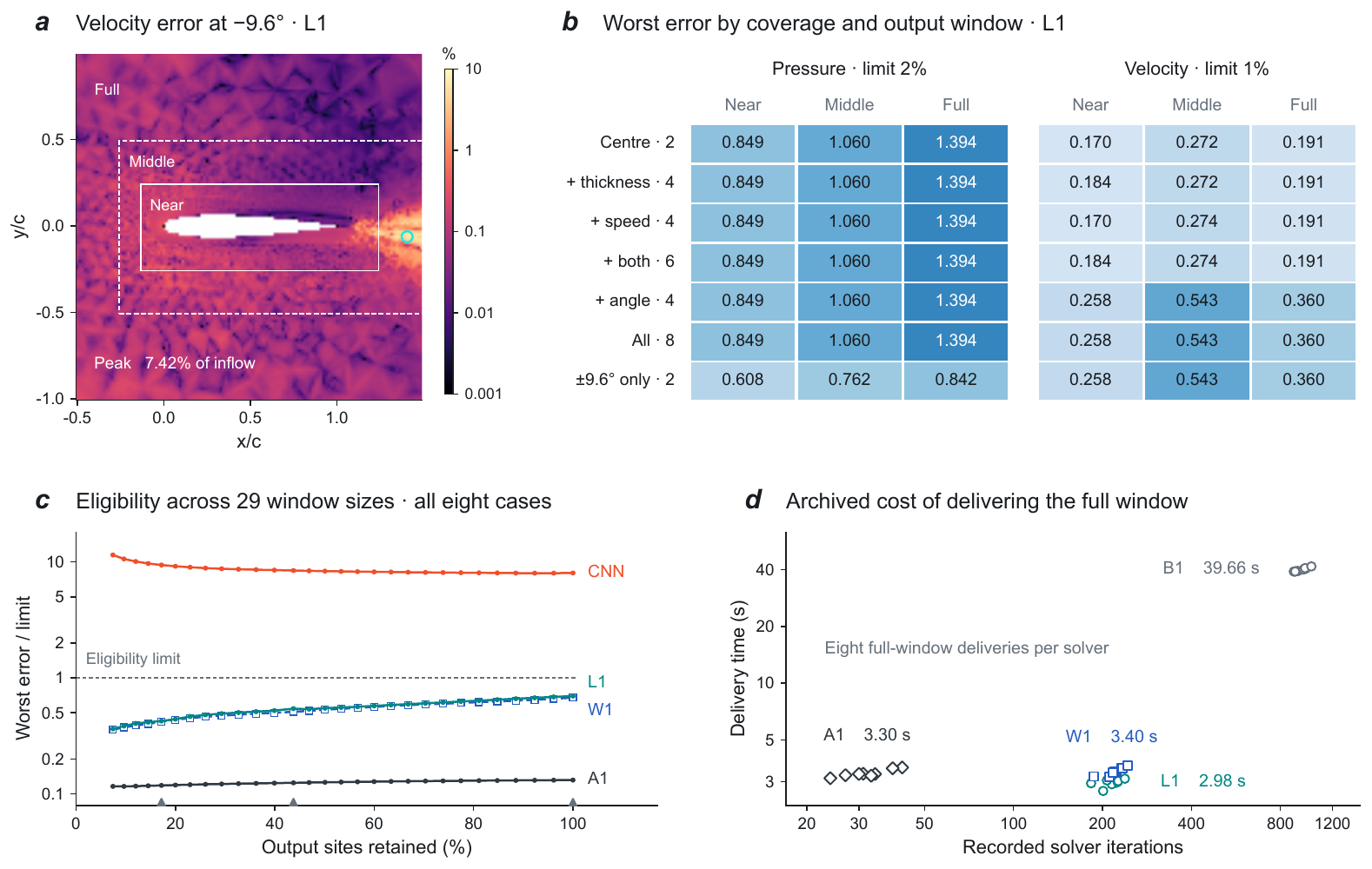}{\textbf{Window-dependent discrepancies in airfoil flow.} The near, middle and full windows cover $88\times32$, $112\times64$ and $128\times128$ points. The local peak uses the inflow speed for normalization. The window statistic uses the norm of the reference velocity. Timing and iteration counts refer to the original full observation window.}
\tagline{A stable feasible set.} At $-9.6^\circ$ the ordinary local solver's velocity discrepancy rises from $0.258\%$ to $0.543\%$ and then falls to $0.360\%$. The wake accounts for $3.58\%$ of fluid points and $89.31\%$ of squared velocity discrepancy. Adding outer flow increases the denominator. Across these archived masks all three numerical alternatives remain eligible while the frozen CNN misses the joint criterion. This is a scoring experiment with no timing for a new smaller-window solve.

\tagline{Implication.} The observed benefit of specializing depends on which symmetries the input class preserves and which evolving states can affect the requested field. A different observation can also change the meaning of a normalized error. Separating those effects gives a more precise numerical comparator for learned field prediction. The experiments do not estimate a universal crossover or the cost of retraining a predictor.

\end{document}